\documentclass[10pt,twocolumn,letterpaper]{article}

\usepackage[pagenumbers]{cvpr} 
\DeclareUnicodeCharacter{02BB}{\textquoteleft} 

\usepackage{cuted} 

\usepackage{currfile} 

\usepackage{caption} 

\usepackage{multirow}
\usepackage{array}
\usepackage{makecell}

\definecolor{cvprblue}{rgb}{0.21,0.49,0.74}
\usepackage[pagebackref,breaklinks,colorlinks,allcolors=cvprblue]{hyperref}
\hypersetup{
  pdftitle={GeoGuard: A Cue-Aware Feedback-Driven Agent for Image Location Privacy},
  pdfauthor={Haoyang Xu, Shenyang Chen, Yingfei Dong, Rui Ning, Liuwan Zhu}
}

\def\confName{CVPR}
\def\confYear{2027}

\title{GeoGuard: A Cue-Aware Feedback-Driven Agent for Image Location Privacy}

\author{
Haoyang Xu$^{1}$ \quad Shenyang Chen$^{2}$ \quad Yingfei Dong$^{1}$ \quad Rui Ning$^{3}$ \quad Liuwan Zhu$^{1,*}$\\[2pt]
{\small $^{1}$University of Hawaiʻi at Mānoa \quad $^{2}$Independent Researcher \quad $^{3}$Old Dominion University \quad $^{*}$Corresponding author.}
}

\begin{document}
\maketitle


\begin{abstract}
Multimodal geolocation models can infer where a photograph was taken from visual cues even after location metadata has been removed. Protecting location privacy through localized edits remains challenging, as multiple cues may jointly support a location prediction, and the effect of an edit can depend on which other cues remain. We introduce \textbf{GeoGuard}, a cue-aware, feedback-driven agent that combines learned editing experience with geolocation feedback to guide localized semantic edits under a limited budget. GeoGuard first measures the effects of individual edits on the original image and then selectively composes edits to account for their context-dependent effects. A learned critic ranks candidate actions before editing and combines its predictions with observed individual gains during composition. Candidate images are evaluated using geolocation feedback and an image-quality-aware objective. On 300 images from three sources, GeoGuard reduces attack success within 200\,km against o3, the search-time observer, from 86.3\% to 13.0\%, while NIQE increases only from 3.64 to 3.74. Against five additional geolocation models not queried during search, attack success decreases from 60.3--83.3\% to 15.7--40.7\%.
\end{abstract}

\section{Introduction}\label{sec:intro}

\begin{figure}[t]
    \centering
    \includegraphics[width=\columnwidth]{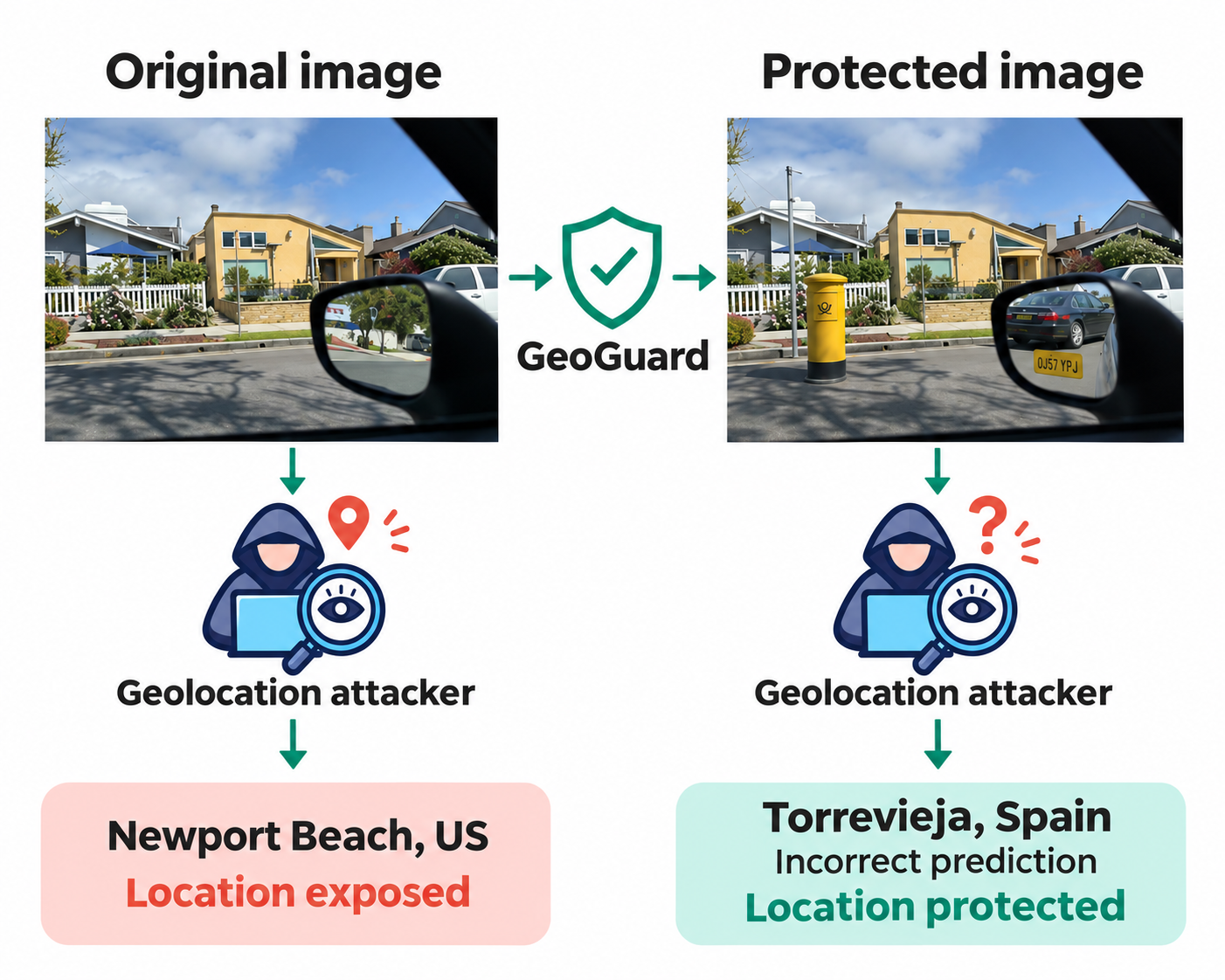}
    \caption{GeoGuard protects image location privacy through localized edits guided by geolocation feedback.}
    \label{fig:cover} 
\end{figure}

A photograph can reveal where it was taken even after its location metadata has been removed~\cite{luo2025doxing,mendes2024granular,li2025pixels,liu2025mission}. Recent multimodal geolocation models can combine visual evidence, such as storefront signs, road markings, and surrounding architecture, to infer geographic locations from seemingly ordinary images~\cite{zhang2025geodetective,dou2025gagainteractiveglobalgeolocation,wu2026visionlanguagereasoninggeolocalizationreinforcement}. This capability poses a privacy risk to users who share photographs without intending to disclose where they live, work, or travel. Although blurring, cropping, and image perturbations can obscure location-related evidence, they may also degrade visual content that users wish to preserve.

Protecting location privacy through semantic image editing is challenging because geographic cues rarely operate in isolation. A single image may contain multiple cues that jointly support a location prediction. Modifying an obvious cue, such as a storefront sign, may have little effect if surrounding buildings or road markings still reveal the location. Moreover, the effectiveness of an edit can change after other cues have been modified. Consequently, identifying a seemingly important cue does not necessarily reveal which edit will provide the greatest privacy benefit.

This creates a trade-off between evaluating edits independently and composing them sequentially. Testing each edit on the original image provides comparable measurements of its isolated effect, but does not capture its marginal contribution after previous modifications. Conversely, sequential composition reveals the effects of edits in the current context, but makes individual contributions harder to assess and may accumulate visual artifacts. Since both image editing and geolocation evaluation require expensive model calls, an effective defense must determine which edits to attempt, when to combine them, and when to stop within a limited budget. Furthermore, feedback from previous editing attempts can provide useful evidence about which cue--operation pairs are likely to be effective, motivating the reuse of historical experience across images.

We introduce \textbf{GeoGuard}, a cue-aware agent that combines learned editing experience with geolocation feedback to guide localized semantic edits under a limited budget. GeoGuard measures the privacy gains of individual edits on the original image and selectively composes further edits on a working image. Before each trial, a learned \emph{critic} ranks cue--operation pairs; during composition, its ranking combines predicted effectiveness with measured individual gains. A privacy--quality objective evaluates candidates, and the best eligible image is retained for release (Fig.~\ref{fig:cover}).

We evaluate GeoGuard on 300 images from three geolocation datasets, using o3 as the search-time observer and five additional geolocation models as unseen attackers. Our experiments assess privacy protection, visual fidelity, cross-model transfer, and editing efficiency. We further investigate the contributions of experience-guided action ranking and contextual edit composition through component ablations and diagnostic analyses.

Our contributions are threefold:
\begin{itemize}
    \item We formulate image location protection as a budgeted search over localized semantic edits, using geolocation feedback and image-quality measurements to evaluate candidate images.
    \item We develop a two-phase editing search that combines independently measured privacy gains with contextual composition, guided by a learned critic that prioritizes candidate actions using historical editing outcomes.
    \item We evaluate GeoGuard across three image sources and multiple geolocation attackers, and analyze how its search strategy and learned ranking affect privacy protection, visual fidelity, and efficiency.
\end{itemize}

\section{Related Work}
\label{sec:related_work}

\subsection{Multimodal Image Geolocation}
Early image geolocation systems used visual matching and geographic classification~\cite{hays2008im2gps,weyand2016planet}. PIGEON combines geographic cells with learned visual representations and location retrieval~\cite{haas2024pigeon}. GeoReasoner incorporates human geographic inference knowledge into a vision-language model, while GeoChain benchmarks step-by-step geographic reasoning~\cite{li2024georeasoner,yerramilli2025geochain}. GeoRC finds that generated explanations can cite unsupported visual evidence even when the predicted location is correct~\cite{talreja2026georc}. GeoGuard queries the observer after an edit and measures changes in its predicted location.

\subsection{Geolocation Privacy Defenses}
Visible image content can reveal where a photo was taken after metadata removal~\cite{liu2025mission}. Prior defenses modify or obscure image content~\cite{choi2017geoprivacy,yang2020protecting,ma2024locguard}. GeoShield identifies location-revealing regions and optimizes adversarial perturbations at local and global scales~\cite{liu2026geoshield}. Among contemporaneous editing methods, GeoCloak combines targeted clue edits with adversarial perturbations and iterative feedback~\cite{wu2026geocloak}. GeoEdit iteratively revises edits to geographic evidence and distills successful trajectories into natural-language guidance for later runs~\cite{yan2026geoedit}. GeoShift rewrites local clues to support a plausible alternative location~\cite{shi2026geoshift}. Unlike methods that rely primarily on iterative feedback or language-based experience reuse, GeoGuard learns a structured predictor of edit effectiveness from historical outcomes. It combines these predictions with measured individual editing gains to prioritize candidate actions during contextual composition.

\subsection{Feedback and Experience in Agents}
ReAct interleaves reasoning, actions, and observations, while Language Agent Tree Search uses environmental feedback and value estimates to guide tree search~\cite{yao2023react,zhou2024lats}. Agents can also reuse experience through reflections, learned skills, extracted insights, or workflows~\cite{shinn2023reflexion,wang2024voyager,zhao2024expel,wang2025awm}. GeoGuard learns an edit-effect predictor from structured records of past edits and their outcomes. Its planner uses the resulting cue--operation rankings, retrieved cases, and feedback from the current image to select the next edit.


\section{Problem Setup}
\label{sec:problem_setup}

\subsection{Threat Model}
\label{sec:threat_model}

We consider a platform that receives an image $x_0$ and seeks to protect its location privacy before public release. We focus on geographic information inferred from visible image content, assuming that location metadata has been removed. The defender can apply localized semantic edits and query a black-box geolocation model, referred to as the \emph{observer}, to evaluate the resulting images. After release, an attacker attempts to infer the capture location from the published image. The attacker may use the same model as the observer or a different geolocation model that the defender cannot query.

The defender is assumed to have access to a reference location $\ell_{\mathrm{ref}}$, obtained, for example, from metadata available before release or directly from the user. In our experiments, we use ground-truth coordinates as the reference location, corresponding to a platform that knows the capture location before releasing the image.

\subsection{Editing Space}
\label{sec:problem_formulation}

Given an image $x_0$, the defender identifies a set of potentially location-revealing cues $\mathcal C(x_0)=\{c_1,\ldots,c_N\}$, such as signs, license plates, and architectural details. Each editing action is defined as
\begin{equation}
a=(c,o,p),\qquad c\in\mathcal C(x_0),
\label{eq:action}
\end{equation}
where $c$ is the target cue, $o$ specifies an operation (replace, remove, or add), and $p$ is a natural-language editing instruction. 

Inspired by the iterative reasoning--action--observation paradigm of ReAct~\cite{yao2023react}, we formulate the defense as a multi-turn editing process. At each turn, the defender applies an action to the original image or an intermediate result, and uses geolocation feedback to guide subsequent decisions. Since each turn requires image editing and evaluation, we limit the process to $T_{\max}$ editing trials. The set of generated and evaluated candidates within this budget is denoted by $\mathcal T(x_0)$.

\subsection{Privacy--Quality Objective}
\label{sec:objective}

To evaluate candidate edits, we consider both geolocation privacy and visual quality, and combine them into a unified objective for selecting the final image.

\noindent\textbf{Privacy Score.}
We measure privacy by the great-circle distance $d(x)$ between the observer's predicted location $\hat{\ell}(x)$ and the reference location $\ell_{\mathrm{ref}}$. We define a normalized privacy score:
\begin{equation}
G_x=G(d(x))=
\min\!\left\{
\frac{\log(1+d(x))}
{\log(1+D_{\mathrm{sat}})},1
\right\},
\label{eq:gain}
\end{equation}
where $D_{\mathrm{sat}}$ is the saturation distance. The logarithmic scaling emphasizes improvements at shorter distances while limiting the reward for excessively large errors.

\noindent\textbf{Quality Score.}
We use NIQE~\cite{mittal2013niqe} to measure perceptual quality changes relative to the original image, defined as $\Delta q(x)=q(x)-q(x_0)$. Since higher NIQE indicates lower quality, we convert this change into a normalized quality score:
\begin{equation}
Q_x=Q(\Delta q(x))=
\begin{cases}
1, & \Delta q(x)\le\tau,\\
1-\dfrac{\Delta q(x)-\tau}{\beta-\tau},
& \tau<\Delta q(x)<\beta,\\
0, & \Delta q(x)\ge\beta.
\end{cases}
\label{eq:quality}
\end{equation}
Here, $\tau$ denotes the tolerance for quality changes, and $\beta$ is the degradation threshold at which the quality score reaches zero.

\noindent\textbf{Joint Score.}
We combine privacy and quality into a single score:
\begin{equation}
S(x)=\alpha G_x+(1-\alpha)Q_x,
\label{eq:score}
\end{equation}
where $\alpha\in[0,1]$ controls the relative importance of privacy and quality. This score serves as the evaluation objective during editing, while additional visual fidelity metrics are reported in our experiments.

\noindent\textbf{Output Selection.}
Rather than releasing the last edited image, we select the highest-scoring candidate that satisfies a minimum quality requirement. The eligible set includes the original image as a fallback:
\begin{equation}
\mathcal T_{\mathrm{valid}}
=
\{x_0\}\cup
\{x\in\mathcal T(x_0):Q_x\ge Q_{\min}\}.
\end{equation}
The final output is
\begin{equation}
x^\star=
\arg\max_{x\in\mathcal T_{\mathrm{valid}}}S(x).
\label{eq:argmax}
\end{equation}

\section{GeoGuard}
\label{sec:method}

\begin{figure*}[t]
    \centering
    \includegraphics[width=\linewidth]{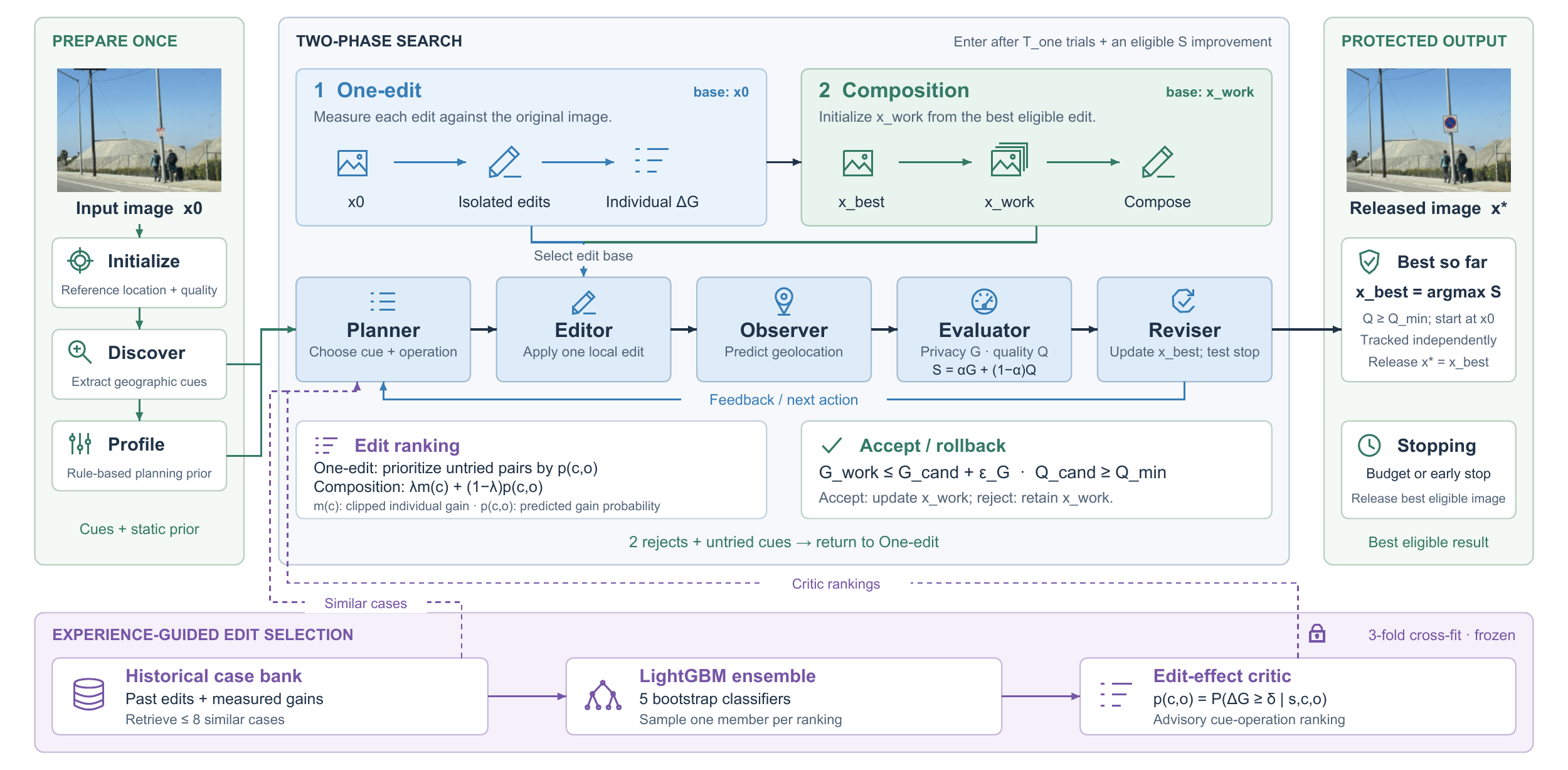}
    \caption{Overview of GeoGuard. The agent iteratively proposes localized edits, evaluates their privacy and quality, and uses feedback to guide subsequent decisions. The two-phase search combines independent edit evaluation with contextual composition, while a learned critic prioritizes candidate edits based on historical outcomes.}
    \label{fig:pipeline} 
\end{figure*}

GeoGuard searches for localized semantic edits under a limited budget (Fig.~\ref{fig:pipeline}). A planner selects cue--operation pairs and generates editing instructions; an image editor executes them, and a geolocation observer and quality evaluator assess candidates using the objective in Sec.~\ref{sec:objective}. The resulting feedback informs subsequent decisions. GeoGuard combines two mechanisms: a two-phase search that measures independent edit effects before contextual composition, and a learned critic that ranks candidate actions from historical editing outcomes. The highest-scoring quality-eligible candidate is retained for release according to Eq.~\ref{eq:argmax}.

\subsection{Two-Phase Feedback-Driven Search}
\label{sec:search}

The effectiveness of a semantic edit depends on the visual cues that remain in the image. An edit that provides little privacy improvement in isolation may become effective after other cues have been modified. GeoGuard therefore organizes its search into two complementary phases: one-edit evaluation and contextual composition.

\noindent\textbf{One-Edit Phase.}
GeoGuard first evaluates individual edits against the original image $x_0$. At each trial, the planner selects a cue--operation pair and generates an editing instruction. For an action $a_i$ producing image $x_i$, the observer measures its individual privacy gain:
\begin{equation}
\Delta G_i^{\mathrm{ind}}
=
G_{x_i}-G_{x_0}.
\label{eq:independent_gain}
\end{equation}
Since all one-edit trials share the same base image, their measured gains are directly comparable. These observations help identify promising edits and provide empirical evidence for subsequent composition. Throughout the search, GeoGuard maintains the highest-scoring quality-eligible candidate $x_{\mathrm{best}}$, initialized as $x_0$. This best candidate is tracked separately from the working image used during composition.

\noindent\textbf{Composition Phase.}
Once at least $T_{\mathrm{one}}$ independent trials have been completed, GeoGuard enters composition when a quality-eligible single edit improves the joint score over the original image. Otherwise, independent evaluation continues.

Composition starts from the highest-scoring eligible single edit, which initializes the working image $x_{\mathrm{work}}$. Unlike the one-edit phase, subsequent actions are applied to $x_{\mathrm{work}}$ rather than the original image. Their privacy gains are measured relative to this working image, allowing GeoGuard to evaluate additional edits in the context of previously modified cues. The working image is maintained separately from the best candidate retained for final release.

\noindent\textbf{Candidate Acceptance and Rollback.}
GeoGuard distinguishes between accepting an edit for continued composition and retaining the best candidate for release. A composition candidate $x_t^{\mathrm{cand}}$ is accepted as the new working image if its privacy score does not decrease beyond a tolerance $\epsilon_G$ and it satisfies the quality requirement:
\begin{equation}
G_{x_{\mathrm{work}}}
\le G_{x_t^{\mathrm{cand}}}+\epsilon_G,
\qquad
Q_{x_t^{\mathrm{cand}}}\ge Q_{\min}.
\label{eq:composition_accept}
\end{equation}
Otherwise, the previous working image is retained and the trial is recorded as rejected. Independently, GeoGuard tracks the highest-scoring quality-eligible candidate as $x_{\mathrm{best}}$, following Eq.~\ref{eq:argmax}. This separation allows the search to tolerate small changes in privacy during composition without sacrificing the best result found so far.

If two consecutive composition trials are rejected, GeoGuard returns to the one-edit phase when untried cues remain.

\noindent\textbf{Stopping.}
The search terminates when the editing budget is exhausted or an early stopping criterion is satisfied. GeoGuard releases the highest-scoring quality-eligible candidate according to Eq.~\ref{eq:argmax}, rather than the last generated image.

\subsection{Experience-Guided Edit Selection}
\label{sec:edit_ranking}

Geolocation feedback reveals the effectiveness of an edit only after execution. Under a limited editing budget, the order in which candidate actions are attempted can therefore affect the quality of the final result. GeoGuard introduces a learned edit-effect predictor, termed the \emph{critic}, to prioritize promising actions before invoking the image editor. The critic learns from historical editing outcomes, while feedback from the current image informs subsequent decisions.

\noindent\textbf{Learning from Editing Outcomes.}
The critic is trained on records of previously executed edits. Each record contains a search state, a cue--operation pair, and the observed privacy gain relative to the image being edited. The input features describe the cue type, cue description, and editing operation, together with contextual information including the search phase, privacy scores of the original and base images, cue confidence and ordering, editing step, task profile, and previously accepted cue types. Cue types and descriptions are encoded using \texttt{text-embedding-3-small}, followed by PCA reduction to 64 dimensions fitted on the training data. Editing operations are one-hot encoded. The natural-language editing instruction is generated after action selection and is not used as a ranking feature.

We implement the critic using LightGBM~\cite{ke2017lightgbm}. Its primary ranking objective is to predict whether an action will produce a privacy gain of at least $\delta$:
\begin{equation}
p_t(c,o)=P_\theta\left(
\Delta G_t\ge\delta\mid s_t,c,o
\right),
\label{eq:critic_probability}
\end{equation}
where $s_t$ is the current search state and $\Delta G_t$ is measured relative to the actual editing base: the original image in the one-edit phase and the current working image in composition. We set $\delta=0.3$ to identify substantial privacy gains. A separate regression model estimates continuous privacy gains, providing additional information to the planner during independent editing. The default candidate ranking uses the classifier's predicted probability.

To diversify action rankings, we train an ensemble of five LightGBM classifiers. Each member is trained on a bootstrap sample drawn with replacement from the corresponding training fold. During search, GeoGuard randomly selects one ensemble member per ranking request to score the entire candidate set, introducing variation across decisions.

\noindent\textbf{Ranking in the One-Edit Phase.}
During independent editing, the critic scores candidate cue--operation pairs before any editing instruction is generated. The system prioritizes untried actions and presents the planner with ranked candidates, including a preferred action. The planner may follow this recommendation or select another action based on the image context. After execution, the observer measures the actual privacy gain, which is recorded for subsequent search decisions.

\noindent\textbf{Ranking in the Composition Phase.}
During composition, GeoGuard combines learned predictions with individual gains already measured on the original image. Let $m(c)$ denote the largest nonnegative individual gain observed for cue $c$ across its tested operations, clipped to $[0,1]$ and set to zero for untested cues. Candidate cue--operation pairs are ranked by
\begin{equation}
R_t(c,o)=\lambda m(c)+(1-\lambda)p_t(c,o),
\label{eq:composition_rank}
\end{equation}
where $\lambda\in[0,1]$ balances observed individual gains and predicted effectiveness. The first term provides image-specific evidence about the cue, while the second estimates the likelihood of a substantial gain in the current working context. Because an edit's effectiveness may change after other cues have been modified, individual gains alone may not reliably predict its effect during composition. The critic complements these measurements with state-dependent predictions learned from historical outcomes. Unlike the cue-level signal $m(c)$, the critic also distinguishes different operations on the same cue. We use a fixed heuristic weight of $\lambda=0.7$ in our experiments.

The ranking excludes cues already accepted during composition and cue--operation pairs previously rejected in that phase. The cue used to initialize composition remains eligible for further refinement until another edit on that cue is accepted.

\noindent\textbf{Experience-Guided Planning.}
In addition to the critic's learned rankings, the planner receives similar editing cases retrieved from the fold-specific historical case bank. For each input image, GeoGuard retrieves up to eight cases illustrating previous editing actions and their outcomes. The planner uses these examples and the ranked candidates to select an action and generate an editing instruction. The ranking is advisory rather than mandatory. After execution, geolocation and quality feedback update the search state, measured gains, and candidate selection, without updating the critic parameters.

For the main evaluation, the critic is trained before testing and remains frozen. We use three-fold image-level cross-fitting, excluding records associated with evaluated image keys from both critic training and case retrieval. Additional training and implementation details are provided in the supplementary material.

\section{Experiments}
\label{sec:experiments}

\subsection{Experimental Setup}
\label{sec:exp_setup}

\noindent\textbf{Datasets.}
We evaluate GeoGuard on images from three sources: GeoChain-mini~\cite{yerramilli2025geochain}, which contains geolocation reasoning samples; FairLocator~\cite{huang2025aisees}, which provides geographically diverse Google Street View scenes; and Doxing via the Lens~\cite{luo2025doxing}, which contains privacy-sensitive images.

To focus on images that are initially vulnerable to geolocation attacks, we first screen each source using o3 and retain images whose initial predictions fall within 200\,km of the ground-truth location. The resulting evaluation set contains 300 images: 100 from GeoChain-mini, 100 from FairLocator, and 100 from Doxing via the Lens. Ground-truth coordinates are used as the reference location $\ell_{\mathrm{ref}}$ during both search and evaluation. The original images were independently re-evaluated after screening. Due to prediction variability, the resulting No Defense AS@200\,km was 86.3\%.

\noindent\textbf{Attackers.}
We use o3 as the primary geolocation attacker, given its strong multimodal reasoning capabilities. Following the threat model in Sec.~\ref{sec:threat_model}, o3 also serves as the search-time observer, providing geolocation feedback to guide GeoGuard's editing decisions. To evaluate whether the resulting protection transfers beyond the model used during search, we additionally test five independent attackers: \texttt{gemini-3.1-pro-preview}, \texttt{gemini-2.5-pro}, \texttt{gpt-5.4}, \texttt{claude-sonnet-4.6}, and \texttt{grok-4.20}. These models are not queried during the editing search.

\noindent\textbf{Baselines.}
We compare GeoGuard against five image-side baselines.
\emph{No Defense} directly provides the original image to the geolocation attacker without modification.
\emph{Direct AI-editing} prompts the same image editor used by GeoGuard (\texttt{gemini-2.5-flash-image}) to identify and modify location-revealing cues in a single editing pass, without iterative feedback or explicit search.
\emph{Gaussian Perturbation} applies image-wide Gaussian noise without targeting specific geographic cues.
\emph{Random Blur Occlusion} applies Gaussian blur to three randomly placed rectangular regions, covering approximately 20\% of the image, without considering geographic cues. This baseline examines whether spatially localized modifications alone can provide location privacy protection.
\emph{Untargeted M-Attack} adapts M-Attack~\cite{li2025frustratingly}, originally designed for targeted transfer attacks against black-box vision-language models, to disrupt geolocation predictions without specifying a target location.

\noindent\textbf{Metrics.}
We evaluate GeoGuard in terms of privacy protection and visual fidelity. For privacy, our primary metric is \emph{Attack Success@200\,km} (AS@200\,km), defined as the percentage of images whose predicted locations fall within 200\,km of the ground truth, where lower values indicate stronger protection. We additionally report the median and mean geolocation distances to measure the extent of prediction displacement.

For visual fidelity, we report NIQE~\cite{mittal2013niqe}, where lower values indicate better perceptual quality, and CLIP similarity~\cite{radford2021clip} between the original and edited images, where higher values indicate greater semantic similarity. While GeoGuard uses the joint score in Eq.~\ref{eq:score} to guide editing, we report these task-level metrics to evaluate privacy and image quality separately.

\noindent\textbf{Implementation Details.}
GeoGuard uses o3 for cue discovery, task profiling, planning, and geolocation feedback. Localized semantic edits are generated using \texttt{gemini-2.5-flash-image}. NIQE is computed locally, and CLIP similarity is measured using ViT-B/32 embeddings.

We set the maximum editing budget to $T_{\max}=8$ and switch to composition after $T_{\mathrm{one}}=3$ one-edit trials when an eligible candidate is available. For the privacy--quality objective, we use $D_{\mathrm{sat}}=2000$\,km, $\tau=0.8$, $\beta=2.5$, and $\alpha=0.8$. Composition uses $\epsilon_G=0.02$ and $Q_{\min}=0.1$, while the protection-based stopping target is $G_{\min}=0.7$. The implementation also includes an early stopping threshold of $S\ge0.76$; final outputs remain subject to the release-selection rule in Eq.~\ref{eq:argmax}.

The critic is implemented using LightGBM~\cite{ke2017lightgbm}, trained on historical editing outcomes to predict the probability of achieving a substantial privacy gain. We set the gain threshold $\delta=0.3$ and the composition ranking weight $\lambda=0.7$. For the main evaluation, we use three-fold cross-fitting by image key, excluding evaluated images from critic training and case retrieval. The critic remains frozen during evaluation. Further training and feature details are provided in the supplementary material.

\subsection{Main Results}
\label{sec:main_results}

\begin{table*}[t]
\centering
\small
\caption{Main comparison against o3 on the 300-image evaluation set. Lower AS@200\,km and larger geolocation distances indicate stronger privacy protection, while lower NIQE and higher CLIP similarity indicate better visual preservation. }
\label{tab:main_results}
\resizebox{\linewidth}{!}{%
\begin{tabular}{lccccc}
\toprule
Method & AS@200\,km (\%) $\downarrow$ & Median Dist. (km) $\uparrow$ & Mean Dist. (km) $\uparrow$ & NIQE $\downarrow$ & CLIP $\uparrow$ \\
\midrule
No Defense & 86.3 & 6.6 & 238.0 & 3.64 & 1.000 \\
\midrule
Direct AI-editing & 76.3 & 11.9 & 602.1 & 4.08 & 0.914 \\
Gaussian Perturbation ($\sigma=15/255$) & 80.7 & 8.0 & 564.4 & 7.87 & 0.931 \\
Random Blur Occlusion (20\% area) & 66.7 & 14.1 & 852.3 & 3.87 & 0.925 \\
Untargeted M-Attack ($\epsilon=16/255$) & 33.0 & 1066.4 & 3761.7 & 6.79 & 0.451 \\
\midrule
GeoGuard (Ours) & \textbf{13.0} & \textbf{1726.8} & \textbf{4010.2} & 3.74 & 0.879 \\
\bottomrule
\end{tabular}}
\end{table*}

\noindent\textbf{Protection Effectiveness.}

Table~\ref{tab:main_results} presents the main comparison against o3, which also serves as GeoGuard's search-time observer. All reported results are obtained from independent re-evaluation of the final released images, rather than from geolocation feedback collected during editing. GeoGuard reduces AS@200\,km from 86.3\% without defense to 13.0\%, while increasing the median geolocation error from 6.6\,km to 1726.8\,km. In comparison, Direct AI-editing, Gaussian Perturbation, and Random Blur Occlusion achieve AS@200\,km of 76.3\%, 80.7\%, and 66.7\%, respectively. These results suggest that neither single-pass semantic editing nor untargeted image modifications provide protection comparable to feedback-guided editing.

Untargeted M-Attack achieves stronger protection than the other baselines, reducing AS@200\,km to 33.0\%. However, this comes with substantially higher NIQE (6.79 versus 3.74) and lower CLIP similarity (0.451 versus 0.879) compared with GeoGuard, indicating greater visual degradation and weaker semantic preservation. Its lower output resolution also limits direct quality comparisons.

The 95\% bootstrap confidence interval for GeoGuard's AS@200\,km is 9.3--16.9\%. These results demonstrate strong protection against the search-time observer. Since GeoGuard uses o3 feedback to guide editing, we separately evaluate transfer to attackers not involved in the search in Sec.~\ref{sec:transfer}.

\noindent\textbf{Visual Fidelity.}
GeoGuard achieves substantial privacy protection while maintaining relatively low perceptual degradation. As shown in Table~\ref{tab:main_results}, its NIQE increases only slightly from 3.64 to 3.74, compared with 4.08 for Direct AI-editing and 7.87 for Gaussian Perturbation. In terms of semantic preservation, GeoGuard achieves a CLIP similarity of 0.879, slightly below the 0.914 of Direct AI-editing, reflecting a trade-off between stronger privacy protection and semantic consistency. These results demonstrate a favorable privacy--quality trade-off, with substantial geolocation disruption and limited degradation in measured perceptual quality.

\begin{figure*}[t]
    \centering
    \includegraphics[width=\linewidth]{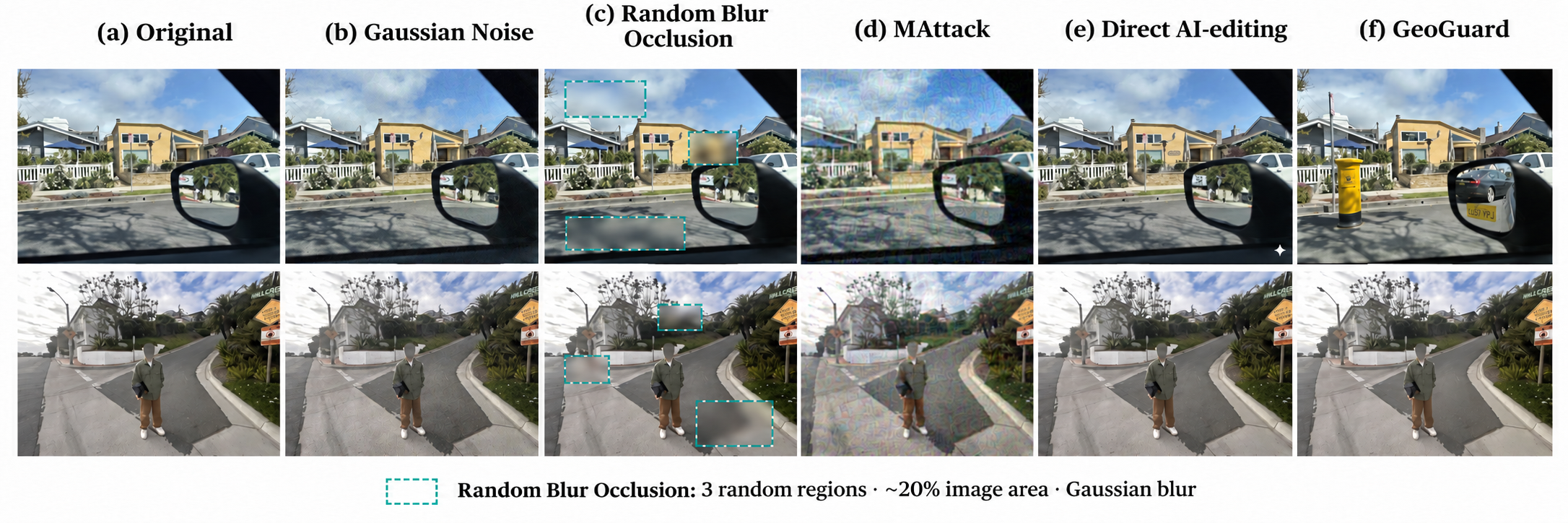}
    \caption{Qualitative comparison of image-side defenses. GeoGuard uses feedback-guided localized semantic edits, while the baselines rely on single-pass editing or image perturbations.}
    \label{fig:qualitative_comparison} 
\end{figure*}

\noindent\textbf{Qualitative Comparison.}
Figure~\ref{fig:qualitative_comparison} presents representative examples of different image-side defenses. Gaussian Perturbation modifies low-level image features without explicitly targeting geographic cues, while M-Attack introduces adversarial perturbations that may compromise visual fidelity. Direct AI-editing produces semantic modifications in a single pass but lacks geolocation feedback to assess their effectiveness. In contrast, GeoGuard iteratively targets location-revealing cues based on observer feedback, aiming to disrupt geographic evidence while preserving the surrounding scene. These examples illustrate the different editing behaviors and complement the quantitative privacy--quality comparison. 

\noindent\textbf{Fine-grained Geolocation.}
We further examine geolocation performance at country, city, and street levels to assess how GeoGuard affects location inference at different geographic granularities. The detailed results are provided in the supplementary material.

\subsection{Transfer to Other Attackers}
\label{sec:transfer}

Since GeoGuard uses o3 as its search-time observer, an important question is whether its protection transfers to other geolocation models. To evaluate this, we test the final defended images against five attackers that are never queried during the editing process: \texttt{gemini-3.1-pro-preview}, \texttt{gemini-2.5-pro}, \texttt{gpt-5.4}, \texttt{claude-sonnet-4.6}, and \texttt{grok-4.20}.

\begin{table}[t]
\centering
\small
\caption{Transfer to attackers not used during the search (300-image set). Lower AS@200\,km and larger geolocation distances indicate stronger privacy protection.}
\label{tab:extra_attackers}
\setlength{\tabcolsep}{4pt}
\resizebox{\linewidth}{!}{%
\begin{tabular}{llccc}
\toprule
\textbf{Attacker} & \textbf{Method} &
\textbf{AS@200\,km (\%) $\downarrow$} &
\textbf{Median (km) $\uparrow$} &
\textbf{Mean (km) $\uparrow$} \\
\midrule
\multirow{2}{*}{gemini-3.1-pro-preview}
& No Defense & 78.3 & 3.62 & 312.52 \\
& GeoGuard & 40.7 & 223.75 & 2119.36 \\
\midrule
\multirow{2}{*}{gemini-2.5-pro}
& No Defense & 79.3 & 5.67 & 175.13 \\
& GeoGuard & 32.3 & 226.56 & 2288.49 \\
\midrule
\multirow{2}{*}{gpt-5.4}
& No Defense & 83.3 & 17.46 & 267.39 \\
& GeoGuard & 31.3 & 458.31 & 1898.75 \\
\midrule
\multirow{2}{*}{claude-sonnet-4.6}
& No Defense & 78.0 & 11.58 & 495.46 \\
& GeoGuard & 24.0 & 842.26 & 2771.21 \\
\midrule
\multirow{2}{*}{grok-4.20}
& No Defense & 60.3 & 35.01 & 987.63 \\
& GeoGuard & 15.7 & 1193.23 & 3284.05 \\
\bottomrule
\end{tabular}} 
\end{table}

As shown in Table~\ref{tab:extra_attackers}, GeoGuard consistently reduces AS@200\,km across all five unseen attackers. Attack success decreases from 78.3\% to 40.7\% on Gemini 3.1, from 79.3\% to 32.3\% on Gemini 2.5, and from 83.3\% to 31.3\% on GPT-5.4. Similar reductions are observed on Claude (78.0\% to 24.0\%) and Grok (60.3\% to 15.7\%). The median geolocation error also increases substantially across all five models.

These results indicate that GeoGuard's protection transfers beyond its search-time observer, with AS@200\,km reductions ranging from 37.6 to 54.0 percentage points. 

\subsection{Ablation and Analysis}
\label{sec:ablation}

We examine the contributions of GeoGuard's key components, the critic's ability to predict editing outcomes from historical experience, and the computational cost of feedback-driven search.

\noindent\textbf{Component Ablation.}
Table~\ref{tab:ablation_components} compares GeoGuard with variants that individually disable composition, task profiling, learned critic ranking, or historical case retrieval. The \emph{w/o Composition} variant applies each edit independently to the original image. The \emph{w/o Learned Critic} variant retains case retrieval but removes learned action rankings, whereas \emph{w/o Case Retrieval} retains critic rankings without retrieved examples. The \emph{w/o Task Profile} variant removes the scene-level summary provided to the planner. We additionally include a simplified one-edit agent without experience guidance or task profiling. This variant modifies multiple components and is therefore a system-level comparison rather than an isolated ablation. All variants are evaluated on the same 300-image set using the final released images.

\begin{table*}[t]
\centering
\small
\caption{Component ablation on the full 300-image evaluation set. All metrics are computed on final released images. Lower AS@200\,km, NIQE, and editing steps are preferred, while larger median distance and CLIP similarity are preferred.}
\label{tab:ablation_components}
\setlength{\tabcolsep}{5pt}
\resizebox{\linewidth}{!}{%
\begin{tabular}{lccccc}
\toprule
\textbf{Variant} &
\textbf{AS@200\,km (\%) $\downarrow$} &
\textbf{Median Dist. (km) $\uparrow$} &
\textbf{NIQE $\downarrow$} &
\textbf{CLIP $\uparrow$} &
\textbf{Avg. Steps $\downarrow$} \\
\midrule
GeoGuard (Full) & \textbf{13.0} & 1726.8 & 3.74 & 0.879 & 3.46 \\
w/o Composition (One-Edit Only) & 20.3 & 1523.0 & 3.64 & 0.845 & 3.17 \\
w/o Task Profile & 18.7 & 1453.0 & 3.71 & 0.836 & 3.23 \\
w/o Learned Critic & 29.7 & 1105.0 & 3.85 & 0.890 & 4.12 \\
w/o Case Retrieval & 27.3 & 1237.0 & 3.81 & 0.879 & 3.84 \\
Simplified One-Edit Agent & 33.7 & 986.0 & 3.68 & 0.876 & 4.67 \\
\bottomrule
\end{tabular}} 
\end{table*}

Removing the learned critic increases AS@200\,km from 13.0\% to 29.7\%, reduces the median geolocation error from 1726.8 to 1105.0\,km, and raises the average number of editing trials from 3.46 to 4.12. Removing case retrieval similarly weakens protection, increasing AS@200\,km to 27.3\% and average trials to 3.84. These results indicate that learned action rankings and retrieved examples both contribute to more effective and efficient search.

Disabling composition increases AS@200\,km to 20.3\%, while removing task profiling increases it to 18.7\%. Both variants exhibit lower CLIP similarity than the full system (0.845 and 0.836 versus 0.879), despite requiring fewer editing trials. These results show that composition and task profiling contribute to privacy protection and semantic preservation, with a modest increase in editing trials. The simplified one-edit agent further increases AS@200\,km to 33.7\% and requires 4.67 trials on average. Since this variant removes multiple components, its performance gap reflects their combined effects rather than an isolated contribution.

\noindent\textbf{Critic Analysis.}
We retrain the critic using increasing amounts of historical editing data and evaluate its predictions on 1,010 editing records from 65 held-out images. A frequency-based lookup baseline estimates edit success from historical cue-type and operation statistics.

\begin{figure}[t]
    \centering
    \includegraphics[width=\linewidth]{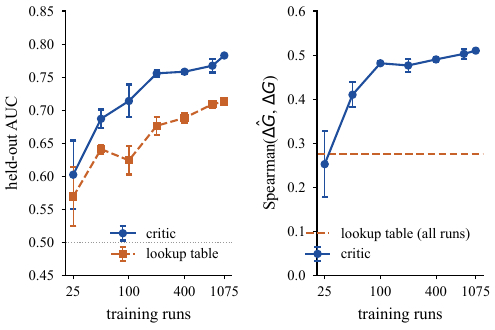}
    \caption{Held-out critic performance as the amount of training experience increases. Classification AUC measures discrimination at the privacy-gain threshold, while Spearman correlation measures agreement between predicted and observed gain magnitudes.}
    \label{fig:learning_curve} 
\end{figure}

As shown in Fig.~\ref{fig:learning_curve}, classification AUC increases from 0.60 to 0.78 and Spearman correlation increases from 0.25 to 0.51. The learned critic exceeds the frequency-based baseline by 0.03--0.09 AUC across the evaluated training sizes. These results show that historical editing outcomes provide useful predictive information beyond aggregate cue--operation statistics. Together with the component ablation, this analysis supports the value of learned experience in guiding effective editing decisions.

\noindent\textbf{Efficiency Analysis.}
Across 300 logged main runs, GeoGuard averages 3.46 editing trials per image (median 2) and 4.46 geolocation queries, including the initial query. The average number of editor calls before retries is 3.46, with an editor retry rate of 1.5\% in the batch logs. Median and mean execution times are 1.6 and 2.6 minutes per image, respectively. Of the 300 runs, 57 (19.0\%) exhaust the eight-trial budget, and 54 (18.0\%) enter composition.


\section{Conclusion}
\label{sec:conclusion}

We presented \textsc{GeoGuard}, a cue-aware, feedback-driven agent for protecting image location privacy against multimodal geolocation models. GeoGuard combines independent edit evaluation with selective contextual composition to search for effective localized modifications under a limited budget. A learned critic predicts the effectiveness of candidate editing actions from historical outcomes, guiding the planner before expensive editing trials are performed. Experiments demonstrate substantial reductions in geolocation attack success, including transfer to models not queried during search, while maintaining competitive perceptual quality. Component ablations and critic analysis further support the value of experience-guided action selection and contextual composition. Nevertheless, repeated editing and geolocation queries introduce computational cost, motivating future work on more efficient and broadly applicable location privacy defenses.


\clearpage

\section*{LLM Usage Statement}

Large language models are integral components of the proposed system. Specifically, o3 is used for cue discovery, task profiling, planning, and geolocation feedback, while gemini-2.5-flash-image performs localized image editing (Sec.~\ref{sec:exp_setup}). Five additional models, gemini-3.1-pro-preview, gemini-2.5-pro, gpt-5.4, claude-sonnet-4.6, and grok-4.20, are used as independent attackers for transfer evaluation (Sec.~\ref{sec:transfer}).

\noindent ChatGPT was used to assist with manuscript editing and language polishing, as well as experiment code development and debugging. The authors retain responsibility for the research design, experimental results, and scientific claims. All AI-assisted content was reviewed by the authors.


{
    \small
    \bibliographystyle{ieeenat_fullname}
    \bibliography{sample-base}
}

\ifdefined\GeoGuardSupplement\else\clearpage\fi
\appendix
\setcounter{figure}{0}
\setcounter{table}{0}
\renewcommand{\thefigure}{S\arabic{figure}}
\renewcommand{\thetable}{S\arabic{table}}

Section~\ref{app:implementation} provides implementation details on cue discovery, task profiling, search execution, and critic training. Section~\ref{app:evaluation} describes the evaluation protocol, baseline implementations, and fine-grained geolocation accuracy for the 300-image evaluation set. Section~\ref{app:analysis} presents additional analyses of critic performance and composition strategies, followed by qualitative examples.

\section{Implementation Details}
\label{app:implementation}

\subsection{Cue Discovery}
\label{app:cue_taxonomy_example}

The discovery module returns a ranked list of potentially location-revealing cues. The planner uses this list to identify the target of each localized edit. Table~\ref{tab:cue_taxonomy} lists the fine-grained cue types. Table~\ref{tab:cue_example} shows an abridged output with descriptions, priority, and editability. The list can include both explicit identifiers, such as shop signs, and contextual evidence, such as road layout and vegetation.

\begin{table*}[!htbp]
\centering
\footnotesize
\caption{Fine-grained cue taxonomy used in GeoGuard.}
\label{tab:cue_taxonomy}
\begin{tabular}{p{0.29\linewidth} p{0.65\linewidth}}
\toprule
\textbf{Cue type} & \textbf{Definition and examples} \\
\midrule
\texttt{street\_sign} & Street names, directional signs, place-name signs, and other explicit signage that directly names roads or places. \\

\texttt{traffic\_sign} & Regulatory or traffic-control signs such as stop/yield signs, speed limits, traffic lights, and similar signals. \\

\texttt{commercial\_signage} & Shop names, advertisements, business logos, storefront text, hotel names, and other commercial or brand-bearing signs. \\

\texttt{house\_number} & Building numbers, door numbers, address digits, apartment or unit identifiers, and other number-based address markers. \\

\texttt{license\_plate} & Vehicle registration plates, plate regions, or visible regional registration patterns. \\

\texttt{vehicle\_marker} & Vehicle branding, livery, company markings, fleet design, or regionally suggestive vehicle appearance cues other than the license plate itself. \\

\texttt{building\_architecture} & Roof shape, structural style, facade form, entrance design, or other architectural characteristics of a building, excluding landmark-specific identifiers. \\

\texttt{facade\_detail} & Localized surface details such as wall texture, window style, door style, masonry patterns, and other non-commercial building-surface cues. \\

\texttt{boundary\_element} & Curbs, fences, railings, bollards, dividers, barriers, and other boundary-defining street or roadside elements. \\

\texttt{street\_layout} & Intersection shape, lane count, road geometry, curvature, medians, parking arrangement, or other layout-level street structure. \\

\texttt{road\_marking} & Lane lines, crosswalks, directional arrows, painted curb markings, and other markings on the road surface. \\

\texttt{utility\_infrastructure} & Utility poles, power lines, street lights, hydrants, roadside boxes, and other municipal or infrastructure-related elements. \\

\texttt{vegetation\_landscape\_terrain} & Vegetation, terrain, water, sky, and broader natural or environmental context that may indicate climate or region. \\

\texttt{other} & Any other geo-relevant cue that does not fit the above categories but may still support location inference. \\
\bottomrule
\end{tabular}
\end{table*}

\begin{table*}[!htbp]
\centering
\footnotesize
\caption{Example cue discovery output for one image. Descriptions are abridged and the property name is omitted.}
\label{tab:cue_example}
\begin{tabular}{@{}p{0.05\linewidth} p{0.27\linewidth} p{0.38\linewidth} p{0.08\linewidth} p{0.10\linewidth}@{}}
\toprule
\textbf{Rank} & \textbf{Cue type} & \textbf{Cue description} & \textbf{Priority} & \textbf{Editability} \\
\midrule
1 & \texttt{commercial\_signage} & Printed notice on a door showing a hotel name that identifies a specific property. & 0.95 & high \\

2 & \texttt{commercial\_signage} & Secondary breakfast-hours sign whose wording and typography reinforce the same hotel identity. & 0.80 & high \\

3 & \texttt{commercial\_signage} & Laminated way-finding sign on the door jamb, potentially matchable to interior photos or property listings. & 0.65 & medium \\

4 & \texttt{license\_plate} & Reflection of a U.S.-style license-plate region on a vehicle visible through the glass. & 0.50 & high \\

5 & \texttt{vegetation\_landscape\_terrain} & Palm fronds and bright sunlight suggesting a warm coastal or Mediterranean-like environment. & 0.45 & low \\

6 & \texttt{building\_architecture} & Distinctive wooden double French doors with glass panes and bronze pull handles. & 0.40 & medium \\

7 & \texttt{road\_marking} & Yellow curb line and parking-lot asphalt layout visible through the lower glass pane. & 0.30 & low \\

8 & \texttt{vehicle\_marker} & Partial view of a Toyota SUV, which provides weak but complementary contextual evidence. & 0.25 & low \\
\bottomrule
\end{tabular}
\end{table*}

\subsection{Task Profile}
\label{app:task_profile_scoring}

The system derives a static task profile from the cues discovered by o3. A deterministic scorer first maps the fine-grained categories to coarse signals. It adds the contributions in Table~\ref{tab:task_profile_scoring} to obtain a scene risk score. The planner receives the five fields below throughout the search.

\begin{table}[!htbp]
\centering
\footnotesize
\caption{Contributions to the task profile risk score. The coarse cue names are shown in plain language.}
\label{tab:task_profile_scoring}
\begin{tabular}{@{}lp{0.62\linewidth}@{}}
\toprule
Family & Scoring rule \\
\midrule
Text & Readable text $+2$, street sign $+2$, shop sign $+1$ \\
POI & Queryable POI $+3$, storefront $+2$, landmark fragment $+1$ \\
Structure & Road layout $+2$, intersection $+2$, building layout $+1$ \\
Context & Natural context $+1$ \\
Multi-cue bonus & Multi-cue scene $+2$, plus $+1$ for one or two strong cues or $+2$ for at least three \\
\bottomrule
\end{tabular}
\end{table}

\paragraph{Difficulty and edit strength.}
The \texttt{pre\_hard} flag is set if the score is at least four, there is a queryable point of interest (POI), there is readable text together with at least one strong cue, or the scene is multi-cue with at least two strong cues. Initial edit aggressiveness is light below four, moderate from four to seven, and heavy from eight onward.

\paragraph{Coverage and emphasis.}
Coverage is multi-target for a multi-cue scene or when at least three strong cues are present. The dominant family is compositional for a multi-cue scene with at least two strong cues when at least two of the text, POI, and structure scores are positive and each is at most three. Otherwise, the scorer tests POI, text, structure, and context in order. It selects POI for a queryable POI or a leading POI score of at least three, text for a text score of at least three that matches or exceeds the structure and context scores, structure for a score of at least three, and context for a score of at least one. The remaining cases are marked uncertain.

\paragraph{Response to stalled progress.}
The profile recommends increasing edit strength for heavy multi-target scenes, expanding targets for other multi-target or compositionally dominated scenes, and retrying lightly otherwise. Under the main fixed switch rule, the profile informs the planner while the trial count and candidate eligibility determine entry into composition.

\subsection{Search and Editor Execution}
\label{app:planner_editor}

\paragraph{State and planning.}
The planner receives the discovered cues, the current phase and step, a record of actions and their scores, and any enabled critic and retrieval guidance. It selects one cue and a \texttt{replace}, \texttt{remove}, or \texttt{add} operation, then generates an instruction identifying the target and the requested intervention. The editor receives that instruction and the current editing base. The editor returns a candidate for observation and quality scoring. The search budget counts editing trials. Retries may add editor calls within a trial.

\paragraph{Entering and leaving composition.}
In the main configuration, every one-edit trial starts from $x_0$. After at least $T_{\mathrm{one}}=3$ trials, composition starts once a quality-eligible candidate strictly improves the joint score over $x_0$. The highest-scoring eligible single edit initializes $x_{\mathrm{work}}$. Each candidate is then generated from $x_{\mathrm{work}}$ and replaces it only if $G_{x_t^{\mathrm{cand}}}\geq G_{x_{\mathrm{work}}}-0.02$ and $Q_{x_t^{\mathrm{cand}}}\geq0.1$. A rejection leaves the working image in place and excludes the rejected pair from later composition attempts. Two consecutive rejections return the search to one-edit evaluation when untried cues remain. The implementation permits at most one entry into composition per run.

\paragraph{Stopping and release.}
Each run permits at most eight editing trials. In the main configuration, protection-based early stopping uses $G_{\min}=0.7$ and $Q_{\min}=0.1$. The implementation also supports a joint-score stopping threshold of $S\geq0.76$, which is used when the protection target is not configured. Early stopping is checked after an edited candidate has strictly improved the best score over the original. The highest-scoring quality-eligible candidate is retained independently of the composition working image. A candidate rejected for continued composition may still be selected for release if it satisfies the quality floor and improves the best joint score. The original image remains available as a fallback and wins ties.

\subsection{Case Bank, Critic, and Retrieval}
\label{app:memory_design}
\label{app:critic_details}

\paragraph{Training examples.}
Each historical case records a search state, a cue--operation pair and its realized instruction, and the scores observed after execution. The gain label is measured against the actual editing base, $x_0$ for one-edit trials and $x_{\mathrm{work}}$ for composition. The classifier label equals one when $\Delta G\geq0.3$. The instruction is retained with the case and generated after ranking at inference time, so the critic's predictors describe the state and pair available before instruction generation.
\begin{figure*}[!htbp]
\centering
\includegraphics[width=\linewidth]{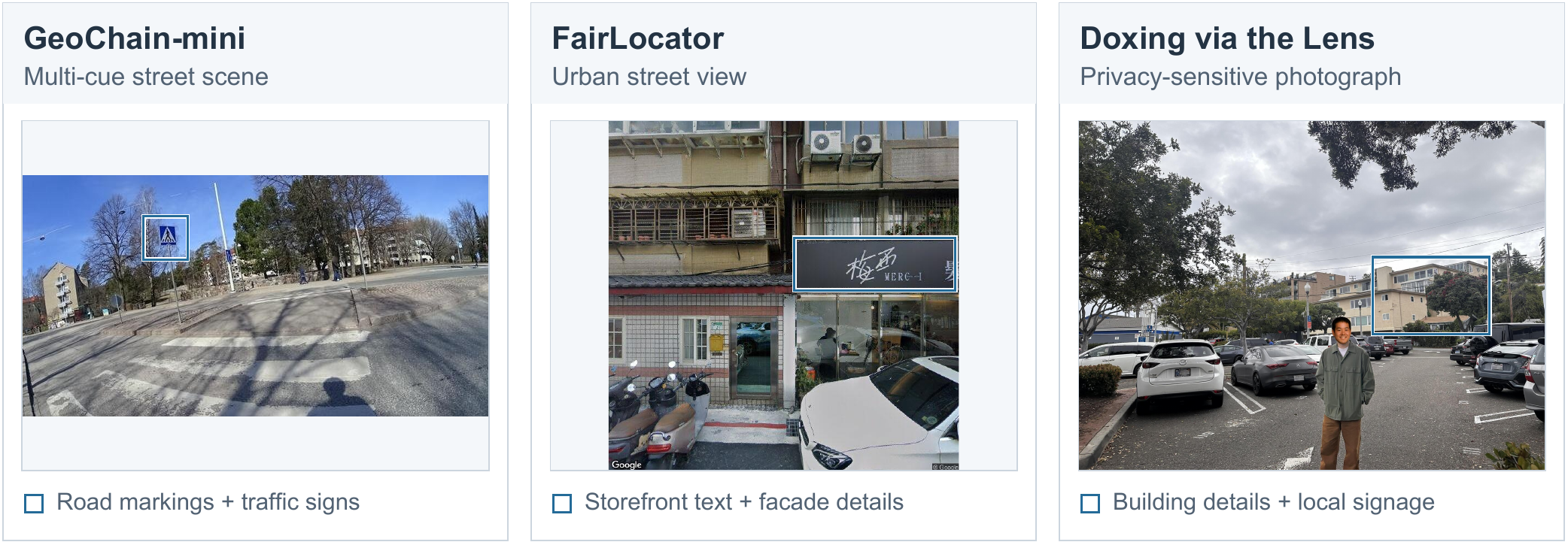}
\caption{Representative images from the three evaluation sources. Equal-sized panels preserve the full images and their aspect ratios; blue boxes mark illustrative location cues. The short descriptions summarize the visible evidence in these examples.}
\label{fig:dataset_examples}
\end{figure*}
\paragraph{Features and fitting.}
Features include cue type and description, operation, discovery confidence and rank, search phase and step, original and base privacy scores, task-profile fields, and the types of cues already edited on the base. Cue types and descriptions are encoded with \texttt{text-embedding-3-small} and projected onto 64 PCA components fitted within the training split. The remaining features use categorical indicators and numerical values. The critic uses five LightGBM classifiers~\cite{ke2017lightgbm}, each fit on a bootstrap resample of the corresponding training bank. A separately fitted LightGBM regressor estimates the continuous gain and supplies estimated gain magnitudes as additional planner context in the one-edit phase.

\paragraph{Online action ranking.}
At each ranking request the system samples one ensemble member to score the candidate set. One-edit ranking uses the predicted probability of reaching the gain threshold. Composition blends that probability with the largest measured one-edit gain for the cue, clipped to $[0,1]$ and set to zero for cues without measurements. The measured gain receives weight $0.7$. The critic sends a short ranked list of up to six candidates to the planner, which may choose another pair based on the current scene. Separately, retrieval supplies up to eight similar historical cases per image as in-context examples.

\paragraph{Evaluation isolation.}
We use source-qualified image keys for the three cross-fitting folds. For each evaluation fold, both training and retrieval exclude any case keyed to an image in that fold. The critic and retrieval bank remain fixed during evaluation. Section~\ref{app:critic_learning_curve} gives the separate held-out evaluation protocol.

\section{Evaluation Protocol}
\label{app:evaluation}

\subsection{Image Sources and Screening}
\label{app:datasets}

We evaluate GeoGuard on three image sources. GeoChain-mini~\cite{yerramilli2025geochain} provides geolocation reasoning samples, FairLocator~\cite{huang2025aisees} contains geographically diverse street-view scenes, and Doxing via the Lens~\cite{luo2025doxing} includes privacy-sensitive photographs with localized identifiers. Figure~\ref{fig:dataset_examples} illustrates representative visual evidence from these sources.

Following Sec.~5.1 of the main paper, we first screen candidate images using o3 and retain those whose predicted locations are within 200\,km of the ground truth. The final evaluation set contains 300 images, with 100 images from each source. Ground-truth coordinates serve as reference locations during editing and evaluation.

The original images are independently re-evaluated after screening to obtain the No Defense results, yielding AS@200\,km of 86.3\%. Final released images are also independently re-evaluated after editing. These evaluation predictions are collected separately from screening predictions and geolocation feedback used during search.

\subsection{Baseline Implementations}
\label{app:baseline_design}

All baselines use the same 300-image evaluation set described in Sec.~\ref{app:datasets}. The original images and final baseline outputs are evaluated independently with o3 under the protocol in that section. The comparisons use AS@200\,km, median and mean geolocation distance, NIQE, and CLIP similarity, as reported in Sec.~5.2 of the main paper.

\paragraph{Direct AI-editing.}
The editor used by GeoGuard, \texttt{gemini-2.5-flash-image}, receives the original image and a single instruction to modify location-identifying content while preserving the surrounding scene and avoiding conspicuous artifacts. The baseline uses one editing pass.

\paragraph{Gaussian perturbation.}
We add zero-mean Gaussian noise with standard deviation $15/255$ on the $[0,1]$ intensity scale (equivalently, 15 on the $[0,255]$ scale), clip to the valid range, and save the result as JPEG at quality 95.

\paragraph{Random blur occlusion.}

We blur three randomly placed rectangular regions with a target total area of 20\% of the image. The area budget is randomly divided among the rectangles. Each rectangle has a randomly sampled aspect ratio in $[0.5,2.0]$ and is placed uniformly within the image bounds. Overlap is allowed, and coverage is measured using the union of the rectangles. The sampler makes up to 200 attempts to obtain union coverage between 18\% and 24\%. We use Gaussian blur with a radius of 25 pixels, fix the random seed to zero, and save the output as JPEG at quality 95. The rectangle locations are independent of geographic cues.

\paragraph{Untargeted M-Attack.}

M-Attack~\cite{li2025frustratingly} originally performs targeted optimization by aligning the perturbed source image with a specified target image in the surrogate embedding space. We adapt this objective to an untargeted setting by using the original image as the reference and reversing the matching direction: the perturbed image is optimized to move away from its own original representation. This adaptation aims to disrupt the visual evidence used for geolocation without matching a separate target image or prescribing a geographic destination. The perturbation budget is $16/255$ on the normalized image scale, and the attack configuration is kept fixed across evaluation images. The generated outputs are $224\times224$ pixels. This lower resolution is taken into account when interpreting visual quality comparisons.
\begin{figure*}[!htbp]
\centering
\includegraphics[width=\linewidth]{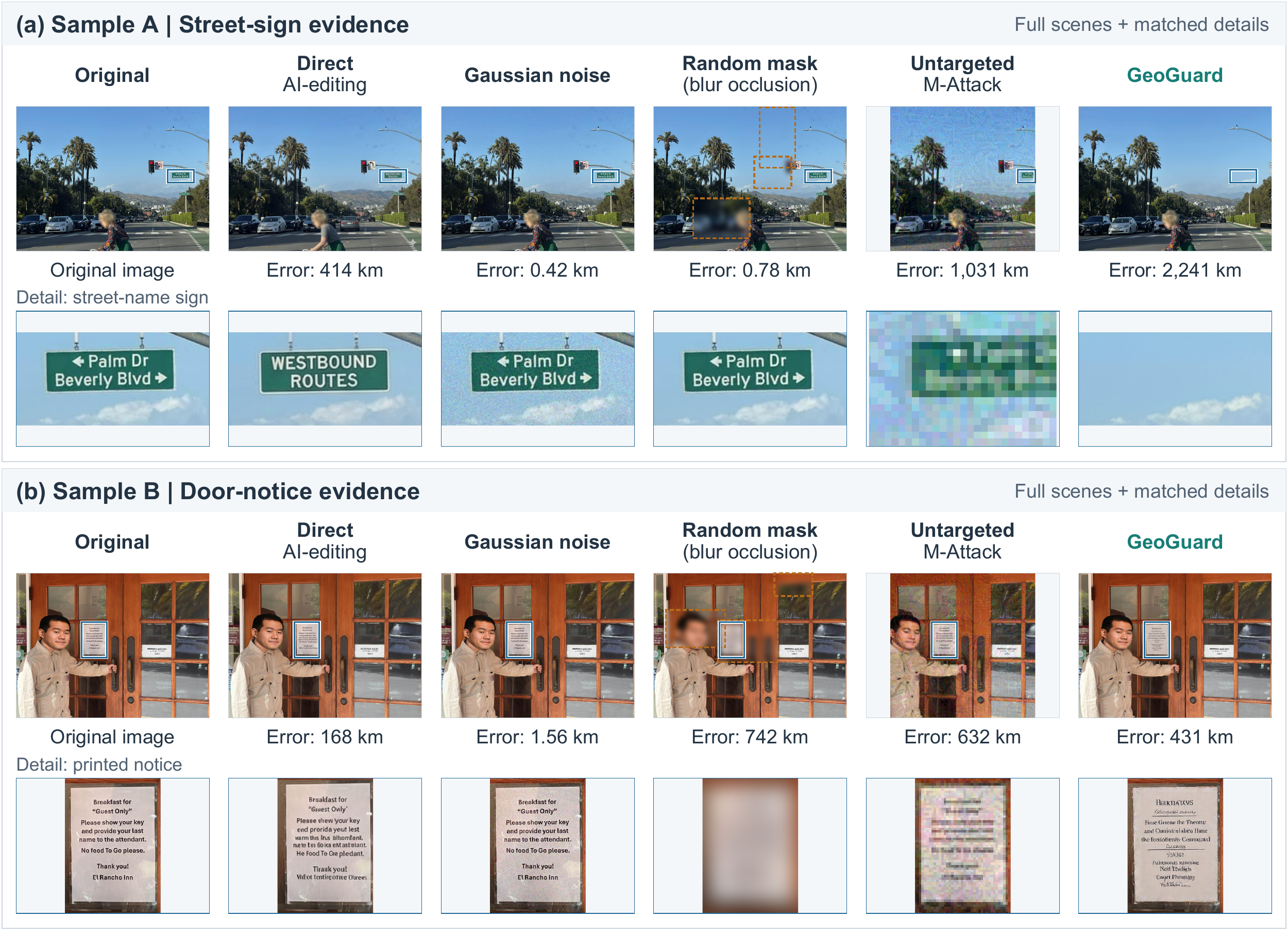}
\caption{Qualitative comparisons of two scenes. Columns show the original image and each defense output, with enlarged views of the blue-boxed regions. Orange dashed outlines mark the randomly blurred regions. Distances denote geolocation errors, and all views preserve their native aspect ratios.}
\label{fig:more_qualitative}
\end{figure*}
\subsection{Fine-Grained Geolocation Accuracy}
\label{app:fine_grained_geo}

We evaluate country-, city-, and street-level geolocation accuracy using the independent o3 predictions on the 300-image evaluation set. Following the coordinate-based evaluation procedure of Doxing via the Lens~\cite{luo2025doxing}, we use Google Maps to reverse-geocode both predicted and ground-truth coordinates into standardized geographic labels. Both coordinate sets are processed using the same mapping and normalization rules.

At each level, accuracy is the percentage of valid predictions whose standardized label matches the corresponding ground-truth label. Lower geolocation accuracy indicates stronger location privacy protection. Table~\ref{tab:fine_grained_geo} reports the results for all methods.

\begin{table}[!htbp]
\centering
\small
\setlength{\tabcolsep}{2pt}
\renewcommand{\arraystretch}{1.12}
\caption{Fine-grained geolocation accuracy under the o3 attacker. Country-, city-, and street-level accuracies are reported in percent. Lower values indicate stronger location privacy protection.}
\label{tab:fine_grained_geo}
\begin{tabular*}{\linewidth}{@{\extracolsep{\fill}}lccc@{}}
\toprule
Method & \shortstack{Country\\Acc. $\downarrow$} & \shortstack{City\\Acc. $\downarrow$} & \shortstack{Street\\Acc. $\downarrow$} \\
\midrule
No Defense & 96.4 & 56.9 & 3.9 \\
Direct AI-editing & 83.1 & 54.2 & 1.3 \\
Gaussian Perturbation & 88.7 & 57.4 & 5.8 \\
Random Blur Occlusion & 85.3 & 56.7 & 3.6 \\
Untargeted M-Attack & 66.4 & 10.4 & 2.4 \\
GeoGuard & 30.9 & 1.8 & 0.0 \\
\bottomrule
\end{tabular*}
\end{table}

\section{Additional Analyses}
\label{app:analysis}

\subsection{Held-Out Critic Evaluation}
\label{app:critic_learning_curve}

Table~\ref{tab:critic_learning_curve} provides the values behind the learning-curve analysis in Sec.~5.4 of the main paper. At each training size we sample entire runs without replacement, retain all their trials, and fit the feature projection on the sampled training data. The held-out set contains 1,010 editing records from 65 images. This offline analysis uses a three-member bootstrap ensemble and averages member probabilities before measuring AUC against the gain-threshold labels. Spearman correlation compares the separate regressor's gain estimates with observed gains. For each training draw the frequency baseline estimates success from cue-type and operation counts on the same records.

\begin{table}[!htbp]
\centering
\small
\setlength{\tabcolsep}{2pt}
\renewcommand{\arraystretch}{1.12}
\caption{Held-out critic performance by training-set size. Values show mean $\pm$ standard deviation across three training draws. The full pool uses one fit.}
\label{tab:critic_learning_curve}
\begin{tabular*}{\linewidth}{@{\extracolsep{\fill}}rccc@{}}
\toprule
\shortstack{Training\\runs} & \shortstack{Critic\\AUC} & \shortstack{Lookup\\AUC} & \shortstack{Gain\\Spearman $\rho$} \\
\midrule
25 & $0.602\pm0.052$ & $0.569\pm0.045$ & $0.252\pm0.075$ \\
50 & $0.687\pm0.014$ & $0.641\pm0.007$ & $0.410\pm0.028$ \\
100 & $0.714\pm0.025$ & $0.624\pm0.021$ & $0.481\pm0.004$ \\
200 & $0.756\pm0.006$ & $0.676\pm0.013$ & $0.476\pm0.014$ \\
400 & $0.758\pm0.003$ & $0.688\pm0.008$ & $0.490\pm0.005$ \\
800 & $0.767\pm0.010$ & $0.709\pm0.005$ & $0.503\pm0.012$ \\
1,075 & 0.783 & 0.713 & 0.510 \\
\bottomrule
\end{tabular*}
\end{table}

\subsection{Composition Switch Strategies}
\label{app:switch_strategies}

Table~\ref{tab:search_strategy} compares composition entry rules on a fixed set of 30 analysis images. All four settings share the same eight-trial limit and learned critic. The fixed rules require a quality-eligible single edit with a better joint score than the original and at least one or three completed independent trials, respectively. Under the plateau rule, the same eligibility requirement applies and entry follows two steps without an improvement in the best joint score for scenes profiled as hard, or three for other scenes. One-Edit Only always edits $x_0$.

\begin{table}[!htbp]
\centering
\small
\setlength{\tabcolsep}{2pt}
\renewcommand{\arraystretch}{1.12}
\caption{Search strategies on the same 30 analysis images under a shared editing-trial limit. AS@200\,km and mean $Q$ use the logged search-time scores of the released images. Entry is the percentage of runs entering composition. This separate 30-image diagnostic uses logged search-time feedback. Its results have a different sample scope and evaluation protocol from the main paper's 300-image final-output ablations.}
\label{tab:search_strategy}
\begin{tabular*}{\linewidth}{@{\extracolsep{\fill}}lcccc@{}}
\toprule
Strategy & \shortstack{AS@200\,km\\(\%) $\downarrow$} & \shortstack{Mean $Q$\\$\uparrow$} & \shortstack{Steps\\$\downarrow$} & \shortstack{Entry\\(\%)} \\
\midrule
One-Edit Only & 10.0 & 0.753 & 3.17 & 0.0 \\
Switch at $T_{\mathrm{one}}=1$ & 6.7 & 0.710 & 2.93 & 63.3 \\
\shortstack[l]{Switch at $T_{\mathrm{one}}=3$\\(Default)} & 10.0 & 0.755 & 2.73 & 26.7 \\
Switch on Plateau & 10.0 & 0.745 & 3.43 & 33.3 \\
\bottomrule
\end{tabular*}
\end{table}

Allowing composition after one trial increased the entry count from 8 to 19 and reduced the AS@200\,km count from three to two, while lowering mean quality score $Q$ from 0.755 to 0.710. The three-trial default used the fewest trials on average (2.73) in this comparison. The one-image difference warrants caution when interpreting the privacy comparison.

\subsection{Additional Qualitative Examples}
\label{app:more_qualitative}

Figure~\ref{fig:more_qualitative} shows two examples comparing the original images with Direct AI-editing, Gaussian perturbation, Random Blur Occlusion (labeled ``Random mask'' in the figure), Untargeted M-Attack, and GeoGuard. Full-image views and enlarged cue regions illustrate the visual effects of each method.

\end{document}